\documentclass{iopjournal}

\usepackage{amsmath}

\usepackage{url}
\usepackage{graphicx}  
\usepackage{float}  

\usepackage{color}
\usepackage{cite}
\usepackage{subcaption}
\usepackage{soul}
\usepackage{placeins}
\usepackage{orcidlink}

\renewcommand{\articletype}[1]{%
  \vspace*{8mm}\noindent\reversemarginpar
  \marginpar{\vspace{-3mm}{\scriptsize\sf\bfseries\MakeUppercase{#1}}}%
}
\AtBeginDocument{%
  \fancyhead{}%
  \fancyfoot{}%
  \renewcommand{\headrulewidth}{0pt}%
  \renewcommand{\footrulewidth}{0pt}%
}

\renewcommand{\articletype}[1]{}
\AtBeginDocument{%
  \fancyhead{}%
  \fancyfoot{}%
  \renewcommand{\headrulewidth}{0pt}%
  \renewcommand{\footrulewidth}{0pt}%
}

\AtBeginDocument{%
  \fancyhead{}%
  \fancyfoot{}%
  \renewcommand{\headrulewidth}{0pt}%
  \renewcommand{\footrulewidth}{0pt}%
}

\begin{document}

\articletype{Paper}

\title{Evaluation of Classifier Performance and Reduced-Electrode Montages for a Pediatric Pictorial P300 BCI}

\author{Austin Jay Bubak$^1$\orcidlink{0009-0007-1857-9144}, Kevin Pitt$^2$\orcidlink{0000-0003-3165-4093}, and Ahad Behboodi$^3$\orcidlink{0000-0003-4193-4769}}

\affil{$^1$Department of Electrical and Computer Engineering, University of Nebraska-Lincoln, Lincoln, NE 68588 USA}
\affil{$^2$Department of Special Education and Communication Disorders, University of Nebraska-Lincoln, Lincoln, NE 68588 USA}\\
\affil{$^3$Department of Biomechanics, University of Nebraska at Omaha, Omaha, NE 68182 USA}

\email{abehboodi@unomaha.edu}


\begin{abstract}
 \textbf{Objective.} Brain–computer interfaces (BCIs) are a promising technology in the field of augmentative and alternative communication (AAC). Among noninvasive electroencephalography (EEG)-based systems, P300-based BCIs have received considerable research attention. These systems rely on classification algorithms to distinguish P300 responses elicited by attended target symbols from responses to nontarget symbols, thereby enabling the BCI to infer the user's intended selection. Despite potential pediatric-specific challenges in detecting P300, classification methods have been more extensively evaluated in adults than in pediatric populations. Pediatrics may present unique challenges related to brain development, attention, and engagement. \textbf{Approach.} This study compared the offline performance of five classification methods, including linear, Riemannian geometry-based, and deep-learning approaches. The  EEG data used for this comparison were collected from 24 typically developing children and three children with motor difficulties. During the EEG collection, participants viewed eight pictorial symbols arranged in a \(2 \times 4\) grid. Then we evaluated the classifier's performance in identifying the target symbol offline. We evaluated within- and cross-participant performance, training-data requirements, and reduced-electrode montages. \textbf{Main results.} In typically developing children, BLDA and RieTan achieved the highest within-participant symbol-selection accuracy (99.5\% after 15 repetitions), with BLDA providing the best balance of decoding performance and computational efficiency and the Riemannian methods performing well with limited training data. An eight-electrode montage maintained broadly comparable performance to the full montage. In the three children with motor difficulties, BLDA and RieTan generally showed stronger and more consistent performance than the other classifiers, particularly with fewer repetitions; however, heterogeneous electrode rankings prevented identification of a common reduced montage. \textbf{Significance.} These findings provide practical guidance for developing more comfortable and clinically feasible P300-based AAC systems for pediatric users.\\
\end{abstract}

\section{Introduction}

Augmentative and alternative communication (AAC) encompasses a range of communication methods and supports used to supplement or replace speech and written language when these forms of communication are not sufficient to meet an individual’s communication needs \cite{1}. Brain–computer interfaces (BCIs) are an emerging technology for enabling access to AAC for individuals with severe motor difficulties\cite{2}. By translating scalp-recorded electrical activity directly into control commands without requiring voluntary neuromuscular execution, Electroencephalography (EEG)-based BCIs provide a safe and non-invasive communication pathway for AAC \cite{3, 4}. \\

A common BCI paradigm used for AAC is the P300 symbol selector, most commonly implemented as a P300 speller \cite{2}. The P300 is an event-related potential (ERP) that is commonly elicited during an oddball paradigm, where infrequent target stimuli are presented among a series of frequent non-target stimuli. The P300 ERP is a positive voltage deflection occurring approximately 300 ms after the target stimulus is presented \cite{5}. \\

The P300 response can be elicited by visual, auditory, or tactile stimuli and used to provide BCI-based access to AAC devices \cite{2}. In the context of AAC, a BCI can use the P300 response to infer which symbol the user is attending to, which we refer to as a P300 BCI. The interface displays a set of characters or symbols that are highlighted in a pseudorandom sequence. When the displayed items are letters of the alphabet, the interface is commonly referred to as a P300 speller, often arranging the letters in a \(6 \times 6\) grid \cite{6, 7}. The user focuses on the desired item and attends to its presentations. Because presentations of the attended target are expected to evoke a P300 response, a classification algorithm analyzes the recorded EEG signals and attempts to identify the item associated with the strongest target-related response, thereby inferring the user’s intended selection\cite{8}.

Therefore, the algorithm used to classify the target versus non-target responses is an important aspect of the P300 BCIs and much research has been put into these methods \cite{6, 9, 10}. Historically, linear classifiers such as Linear Discriminant Analysis (LDA) perform well despite their simplicity \cite{9}, especially when used along with spatial filtering methods such as xDAWN \cite{11}. More recently, classifiers using Convolutional Neural Networks (CNNs) and Riemannian Geometry have also exhibited strong performances and often outperform linear classifiers \cite{9}. For example, \cite{12} describes a Riemannian geometry-based classifier that achieves an ROC-AUC of 0.89, compared to 0.86 for the two other algorithms tested: a stepwise LDA (SWLDA) and xDAWN spatial filtering combined with LDA. A CNN proposed in \cite{13} achieved a significantly higher ROC-AUC $(p < 0.05)$ than a Riemannian geometry-based classifier on a P300 dataset, with the CNN achieving an ROC-AUC of $\sim$0.92 compared to $\sim$0.87 of the Riemannian classifier.
 
Although much research has been done examining P300 classifiers on adult datasets, there has been very little investigation on how they translate to pediatric datasets. Differences in brain development, high variances in the amplitude and latency of the P300 ERP, attention spans, and engagement level may affect classifier performance, meaning that conclusions made about these algorithms for adult EEG may not generalize to children.

For example, \cite{14} reported auditory P300s in single trials were much harder to consistently detect in younger children than in adults, suggesting that individual-epoch classification may be more challenging in pediatric populations. A study comparing P300 responses in children of varying ages found that P300 amplitudes increase with age while latency decreases until late adolescence, most significantly until around ages 8-11 \cite{15}. Thus there may be much variance in P300 signals for children under age 11, possibly affecting P300 classification across subjects.\\

The electrode montage - the specific locations and number of electrodes in the EEG cap - used for the BCI is another important consideration, particularly for clinical translation. Although 32- and 64-channel EEG caps are commonly used, strong P300 responses are typically concentrated within a smaller subset of electrodes, particularly over central-parietal regions \cite{5}. Restricting the montage to the most informative electrodes could reduce setup and calibration time, improve comfort and tolerability, lower equipment and computational requirements, and facilitate use by clinicians outside specialized EEG laboratories \cite{16}. However, physiological differences between individuals must be taken into account, as individualized channel selection can improve performance compared with a fixed montage \cite{17}. This may be particularly important for users with neurological conditions, such as cerebral palsy, for whom personalized electrode subsets have been shown to significantly improve performance \cite{18}.\\

Given the need to identify accurate, computationally efficient, and clinically practical decoding approaches for pediatric P300 BCI-AACs, this study compares several common classification algorithms used for P300 BCIs on a pediatric dataset and investigates how spatial filtering and electrode selection affect the performance of a P300 symbol selector that uses a grid of pictorial symbols to elicit P300 responses. Pictorial symbols may be particularly appropriate for pediatric AAC applications because they do not require the user to rely on written language to identify the desired selection, which may be advantageous for children with limited or developing literacy skills. Furthermore, relatively little work has investigated the classification of symbol-based P300 BCIs, particularly in pediatric populations. Thus, this study provides a comparison of commonly used classification approaches in a pediatric, symbol-based P300 BCI while also examining the effects of spatial filtering and electrode selection. These benchmarks will hopefully serve as guidance for researchers developing these BCI systems for pediatric populations.\\

\section{Materials and Methods}

\subsection{Participants}

Twenty-four typically developing (TD) children (M = 10.5 years, range = 8–13, SD = 1.58, 3 left-handed, 21 right-handed) and three children with motor difficulties participated in this study. Out of the three children with motor difficulties, one had cerebral palsy (12 years, male, right-handed) and the other two had Duchenne muscular dystrophy (M = 12.1 years, range = 12.1–12.2, SD = 0.06, both right-handed). This study was performed in accordance with the Declaration of Helsinki. This human study was approved by University of Nebraska–Lincoln Institutional Review Board  - approval: IRB \# 00023847. All parents, guardians or next of kin provided written informed consent for the minors to participate in this study. The classifiers were evaluated in TD children and children with motor difficulties.

\subsection{Experimental Procedure}
 Participants viewed eight pictorial symbols—a ball, dog, lamp, flower, clock, painting, television, and telephone—arranged in a \(2\times 4\) grid on a gray background. To align the BCI interface with established AAC research, the pictorial stimuli were adapted from symbols used in a previous AAC investigation \cite{19}. During each trial, one symbol was designated as the target. Each of the eight symbols was highlighted individually with a green border for 0.1 s, followed by a randomly selected interstimulus interval of 0.15–0.20 s. A stimulus presentation was defined as one highlighting of a single symbol. A stimulus repetition consisted of one complete round in which each of the eight symbols was highlighted once in a randomized order, resulting in eight stimulus presentations. Each trial comprised 15 stimulus repetitions during which the participant attended to the same target symbol. Thus, each trial contained 120 stimulus presentations: 15 target and 105 nontarget presentations. For offline analysis, one stimulus-locked EEG epoch was extracted following each presentation, yielding 120 EEG epochs per trial. Each participant completed eight trials, with each of the eight symbols serving as the target in one trial.\\

EEG data were collected via a 32-channel LiveAmp system (Brain Products GmbH, Germany). In order to achieve a bilateral earlobe reference, one of the EEG channels was attached to the right earlobe while the device reference was attached to the left earlobe. This resulted in 31 recording EEG channels. Participants were seated in a dimly lit sound-attenuated booth to minimize environmental distractions.

\subsection{Data Pre-Processing}
EEG data were sampled at 500 Hz and filtered (0.53-30 Hz passband). It was then segmented into 1.2-s stimulus-locked EEG epochs extending from 0.2 s before to 1.0 s after each stimulus presentation. The 0.2-s prestimulus interval was used for baseline correction. Independent Component Analysis was used to remove eye-blink and an artifact rejection was applied in which epochs containing voltages $>125 \mu V$ or $<-125\mu V$ are discarded. Finally, the epoch window was restricted to 0.1-0.9 s and downsampled to 50 Hz. All pre-processing and classification was performed offline using Python and the MNE-Python library.

\subsection{xDAWN Spatial Filtering}
xDAWN is a commonly used spatial filtering technique that simultaneously enhances the evoked response of an ERP and reduces the dimensionality of the data \cite{11}. It learns weighted combinations of signals across electrodes that maximize the ERP's signal-to-noise ratio, producing a smaller set of informative virtual channels for classification. In preliminary experiments, xDAWN generally improved classification performance and reduced training and prediction times, so five xDAWN spatial filters were used to transform the EEG data before training the linear and Riemannian classifiers. xDAWN was not applied to the CNN, whose convolutional layers learn spatial filters directly from the multichannel EEG data. In some cases, the EEG covariance matrices were ill-conditioned because the data contained spatial dimensions with near-zero variance. Before xDAWN spatial filtering, a principal component analysis (PCA)-based projection was therefore applied to remove these near-null dimensions, improving numerical stability while preserving nearly all variance in the EEG signals. We used pyRiemann's xDAWN implementation for our analyses.

\section{Classification Algorithms}

\subsection{Linear Methods}

For much of EEG-Based BCIs history, linear classifiers have been the standard. In particular, Linear Discriminant Analysis (LDA) and variants of the algorithm have been successfully used in BCI systems for years. LDA is a relatively simple and lightweight algorithm that creates a linear decision boundary by projecting data onto a hyperplane in a manner that minimizes within class scatter and maximizes mean distance between classes.  We have selected 2 commonly used LDA algorithms for our classifier comparison.

\subsubsection{Stepwise Linear Discriminant Analysis}
Stepwise LDA (SWLDA) is an extension of Linear Discriminant Analysis which iteratively adds and removes features from the  model based on statistical significance tests. SWLDA has been widely used for P300 classification and is implemented in BCI2000, a general-purpose software platform for BCI research and development \cite{20}. SWLDA uses forward and backward selection to construct the classifier iteratively. The forward-entry threshold determines whether a candidate feature is statistically eligible to enter the model, whereas the backward-removal threshold determines whether a previously selected feature should be removed. The \(p\)-value quantifies the statistical contribution of each candidate feature to the regression model, conditional on the features already selected. For this study, the recommended parameters of $p_{forwards} < 0.1$ and $p_{backwards} > 0.15$ were used. Features with \(p < 0.10\) were eligible to enter the model, whereas selected features with \(p > 0.15\) were removed. The model adds and removes features until convergence or until 60 features have been selected \cite{6}. Because a native SWLDA implementation is not included in Python's scikit-learn library, SWLDA was implemented in Python as a custom scikit-learn-compatible estimator validated against MATLAB's stepwisefit function\footnote{\url{https://github.com/AustinBubak/StepwiseLinearDiscriminantAnalysis}}.

\subsubsection{Bayesian Linear Discriminant Analysis}
Bayesian LDA (BLDA) is another variant of LDA. BLDA applies Bayesian regularization by assigning a zero-mean Gaussian prior distribution to the classifier weights. This prior expresses the assumption that, before observing the training data, large weight values are unlikely. The training data are then used to update the prior and obtain a posterior distribution over the weights, with the posterior mean used as the final classifier-weight vector. By shrinking poorly supported weights toward zero, this approach reduces sensitivity to noise and helps prevent overfitting \cite{21}. BLDA was implemented using scikit-learn's Bayesian Ridge regression function with a custom wrapper to convert regression scores to probabilistic predictions.

\subsection{Riemannian Geometry}
Riemannian Geometry-based methods are a relatively newer approach to classification for BCIs that use the covariance matrices of EEG epochs as features \cite{12}. These matrices capture both the variance within individual EEG channels and the shared variation between channels. Because covariance matrices lie on the curved manifold of symmetric positive-definite (SPD) matrices, their dissimilarity is more appropriately quantified using a Riemannian metric that accounts for this geometry rather than treating the matrices as points in a flat Euclidean space. Riemannian classification was implemented in Python using the pyRiemann library and xDAWN filtered covariance matrices were estimated using Ledoit-Wolf regularization.

\subsubsection{Minimum Distance to Riemannian Mean}
The simplest algorithm using Riemannian Geometry is Minimum Distance to Riemannian Mean (MDM). During training, the Riemannian mean of each class is calculated. When a new EEG epoch is presented, the Riemannian distance between its covariance matrix and each class mean is calculated and the epoch is assigned to the class with the nearest mean \cite{12}.

\subsubsection{Classification in Riemannian Tangent Space}

Another method of using Riemannian Geometry for EEG classification is to project all data onto a hyperplane tangent to the Riemannian mean of the training data on the manifold. On this tangent hyperplane, we can more easily perform classification using conventional Euclidean classifiers, such as logistic regression or LDA. Thus, unlike conventional LDA applied directly to EEG-derived features, tangent-space LDA operates on features derived from covariance matrices. These methods can often outperform MDM at the cost of increased algorithmic complexity due to the extra data projection step. In preliminary analyses, logistic regression applied to the tangent-space features outperformed LDA applied to the same features. Therefore, logistic regression was selected for the tangent-space pipeline, hereafter referred to as RieTan \cite{10}.

\subsection{Deep Learning}
Deep learning has become an attractive classification approach across many fields because of its capacity to learn complex, nonlinear decision boundaries. Additionally, deep learning methods reduce the need for handcrafted feature extraction by learning relevant representations directly from the input data.

\subsubsection{EEGNet}
EEGNet is a compact convolutional neural network designed for EEG-based BCI classification and has demonstrated competitive performance across paradigms, including P300 detection \cite{13}. Its parameter-efficient architecture learns temporal and spatial features directly from multichannel EEG, making it suitable for datasets with relatively limited training samples. Preliminary analyses showed that EEGNet-4,2, comprising four temporal filters (F=4) and two spatial filters per temporal filter (D=2), outperformed EEGNet-8,2 while requiring fewer trainable parameters. Therefore we selected EEGNet-4,2 for our comparison using the authors' official TensorFlow/Keras implementation \footnote{\url{https://github.com/vlawhern/arl-eegmodels}}. The data were resampled to 128 Hz rather than 50 Hz, consistent with the original EEGNet implementation \cite{13}. One-third of the training data was reserved for validation using a stratified split at the session level. Training used early stopping based on validation loss, with a patience of 50 epochs and a maximum of 200 epochs. xDAWN was not applied because EEGNet learns spatial filters directly through its convolutional layers \cite{13}.

\section{Classifier Evaluation Methods}

\subsection{Offline BCI Evaluation}
To evaluate offline BCI performance, leave-one-trial-out cross-validation was used. In each of the eight folds, one trial was reserved for testing, while the remaining seven trials were used for training the classifiers and fitting xDAWN spatial filters. Performance was evaluated using two complementary metrics. Epoch classification accuracy was defined as the proportion of EEG epochs elicited by individual stimulus presentations that were correctly classified as target or non-target. Symbol-selection accuracy was defined as the proportion of held-out trials in which the BCI correctly identified the participant’s intended symbol. Within each held-out trial, evidence for each candidate symbol was accumulated across successive stimulus repetitions by summing the log-odds derived from the classifier outputs associated with that symbol’s presentations. After each repetition, the symbol with the greatest accumulated evidence was selected, allowing symbol-selection accuracy to be evaluated as a function of the number of repetitions. \\

For each held-out trial, symbol selection was evaluated after each of the 15 stimulus repetitions. Symbol-selection accuracy at each repetition was first calculated across the eight leave-one-trial-out cross-validation folds for each participant and then averaged across participants to generate the performance curves.\\

Because each stimulus repetition contained one target presentation and seven nontarget presentations, the epoch-level classification problem had a 1:7 target-to-nontarget class imbalance. A trivial classifier that labeled every epoch as non-target would therefore achieve an epoch-level accuracy of 87.5\%, making accuracy alone potentially misleading. Accordingly, performance was also evaluated using the area under the precision–recall curve (PR-AUC), which summarizes the trade-off between precision and recall for the minority target class. Because target epochs constituted 12.5\% of all epochs, the expected PR-AUC for a classifier with no discriminative ability was 0.125. PR-AUC and symbol-selection accuracy therefore complemented epoch-level accuracy by evaluating target detection and practical BCI selection performance, respectively.\\

Another important characteristic of a classifier is the amount of training data needed to achieve desired performance. This is especially important for BCIs as lengthy calibration times and trials reduce device usability and practicality of the system.To determine how much participant-specific calibration data were required, we evaluated each classifier using progressively larger training sets, as presented in Figure 2. For each participant, the classifier was trained using between one and seven of the eight available trials. The trials not included in the training set were reserved for testing. For each training-set size, symbol-selection accuracy was calculated after accumulating evidence across all 15 stimulus repetitions in each test trial. Performance was then averaged across all possible combinations of training and test trials and across participants to generate a learning curve for each classifier.\\

Average training and prediction times of each classifier were also recorded. Because these measurements are influenced by implementation details, software optimization, and computing hardware, they should be interpreted as approximate indicators of relative computational cost rather than definitive benchmarks of real-time performance. To evaluate statistical differences across classifiers in typically developing participants ($N=24$), non-parametric Friedman tests were conducted on symbol-selection accuracy and PR-AUC, followed by post-hoc pairwise Wilcoxon signed-rank tests with Holm-Bonferroni correction ($\alpha = 0.05$).

\subsection{Cross Subject Generalization}
Another important consideration for BCI systems is cross-subject generalization, in which a classifier trained on one or more participants is applied to a novel subject with little or no user-specific calibration. This reduces or eliminates the need for calibration and decreases training/setup times. In order to examine the feasibility of cross-subject generalization for each of the classifiers, a subject-wise cross validation was performed in which one subject was held out as the testing set while all other subjects were used for training \cite{22}.\\

\subsection{Electrode Selection}
To identify a smaller electrode subset suitable for a more ergonomic BCI, we evaluated the number and location of electrodes required to maintain adequate classification performance. A common electrode-selection approach is sequential forward selection (SFS) or sequential backward selection (SBS). SFS begins with no electrodes and iteratively adds the electrode that produces the greatest improvement in accuracy, whereas SBS begins with the full montage and iteratively removes the electrode causing the smallest reduction in accuracy \cite{17}. Because Riemannian methods require at least 2 channels to create covariance matrices, backwards selection was used, stopping when 2 electrodes remained in the model. For a more comprehensive investigation, the 2 top classifiers based on PR-AUC were chosen and SBS was applied with each of these classifiers on all participants.\\ 

For each participant and classifier, electrodes were ranked according to the stage at which they were removed during sequential backward selection, with electrodes retained until later stages receiving higher rankings. Rankings were averaged across participants, and epoch-level classification accuracy was recorded as a function of the number of retained electrodes. xDAWN was not applied during SBS so that changes in performance could be attributed directly to the inclusion or removal of individual physical electrodes.\\

For each of the top two selected classifiers, the participant-averaged electrode rankings were used to propose eight- and 16-electrode montages. Each classifier was then evaluated in the standard pre-processing pipeline (including xDAWN) using three electrode configurations: the original full montage, the 16-electrode montage, and the eight-electrode montage. Symbol-selection accuracy was compared across the three configurations to determine whether the reduced montages maintained performance comparable to the full montage. The same statistical tests used for the classifier evaluation were also performed between the different montages to evaluate statistical significance.

\section{Results}

\subsection{Classifier Comparison}

Figure 1 shows the symbol-selection accuracy of each classifier, averaged across all participants. RieTan and BLDA demonstrated the highest symbol-selection accuracy. Additional metrics such as epoch-level accuracy and PR-AUC are given in Table 1. BLDA  outperforms the other linear classifier, achieving accuracies on par with the RieTan method while having fast training and prediction times. As shown in Table 1, MDM achieved epoch-level accuracy below the 87.5\% majority-class baseline but still demonstrated high symbol-selection accuracy after evidence was accumulated across stimulus repetitions. This discrepancy indicates that epoch-level accuracy did not fully reflect the classifier’s ability to rank target responses above non-target responses during symbol selection. PR-AUC therefore provides a more informative comparison of target-detection performance across classifiers, while symbol-selection accuracy reflects their practical BCI performance. A Friedman test across typically developing participants revealed a significant overall effect of classifier on both symbol-selection accuracy at 15 repetitions ($\chi^2(4) = 28.72, p < 0.001$) and PR-AUC ($\chi^2(4) = 80.17, p < 0.001$). Post-hoc Wilcoxon signed-rank tests with Holm-Bonferroni correction indicated that BLDA achieved a significantly higher PR-AUC than all other classifiers ($p_{\text{holm}} \le 0.001$). While BLDA, RieTan, and MDM all reached comparable high symbol-selection accuracies after 15 repetitions ($\ge 99\%$), BLDA and RieTan demonstrated superior target-detection performance (PR-AUC of $0.69$ and $0.66$, respectively) compared to MDM ($0.59$) and EEGNet ($0.45$).\\

\begin{table*}[!ht]
\centering
\caption{Within-participant classifier performance in typically developing children. Performance was averaged across typically developing participants. “Acc 15 Reps” denotes symbol-selection accuracy after accumulating evidence across 15 repetitions, with each repetition consisting of highlighting each of the eight symbols once. $\pm$ denotes standard deviation across participants.}
\begin{tabular}{lcccccc}
\hline
\textbf{Classifier} & \textbf{Accuracy} & \textbf{PR-AUC} & \textbf{ROC-AUC} & \textbf{Acc 15 Reps} & \textbf{Train Time (ms)} & \textbf{Predict Time (ms)} \\
\hline
BLDA & $ 91.0 \pm 2.5 \% $ & $0.69 \pm 0.15$ & $0.90 \pm 0.05$ & $99.5 \pm 2.5 \%$ & 66.14 & 3.00\\
SWLDA & $91.3 \pm 2.6 \%$ & $0.65 \pm 0.16$ & $0.89 \pm 0.06$ & $94.0 \pm 7.1\%$ & 196.73 & 2.72 \\
MDM & $84.5 \pm 5.6 \%$ & $0.59 \pm 0.17$ & $0.87 \pm 0.06$ & $99.0 \pm 3.4 \%$ & 488.05 & 71.48 \\
RieTan & $91.3 \pm 2.6\%$ & $0.66 \pm 0.14$ & $0.89 \pm 0.05$ & $99.5 \pm 2.5\%$ & 467.47 & 54.14 \\
EEGNet & $88.7 \pm 2.0\%$ & $0.45 \pm 0.13$ & $0.80 \pm 0.09$ & $93.3 \pm 16\%$ & 68648.59 & 185.42\\
\hline
\end{tabular}
\end{table*}

\begin{figure}[H]
\begin {center}
\includegraphics[width=0.6\textwidth]{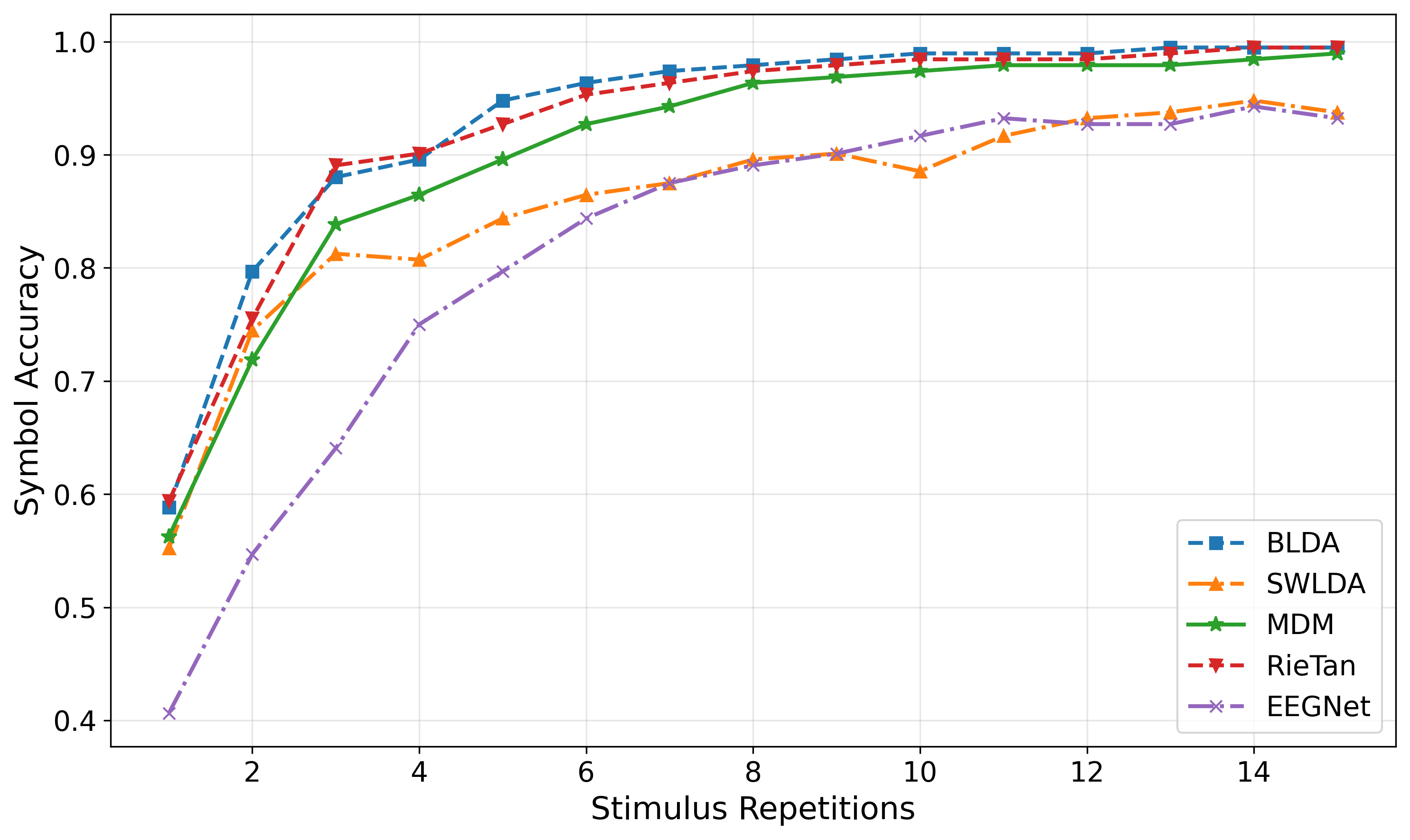}
\caption{Symbol-selection accuracy as a function of the number of accumulated stimulus repetitions, where each repetition consisted of highlighting each of the eight symbols once. Results were averaged across typically developing participants.}
\label{fig:acc_v_flash}
\end {center}
\end{figure}

The symbol-selection learning curves for each classifier are shown in Figure 2. While all the classifiers excluding SWLDA and EEGNet level off at a similar accuracy, the Riemannian methods and BLDA outperform the others when very little training data is present. All three achieve over 90\% symbol-selection accuracy after 15 repetitions when only 1 trial is used to train the model.\\

\begin{figure}[H]
\begin {center}
\includegraphics[width=0.6\textwidth]{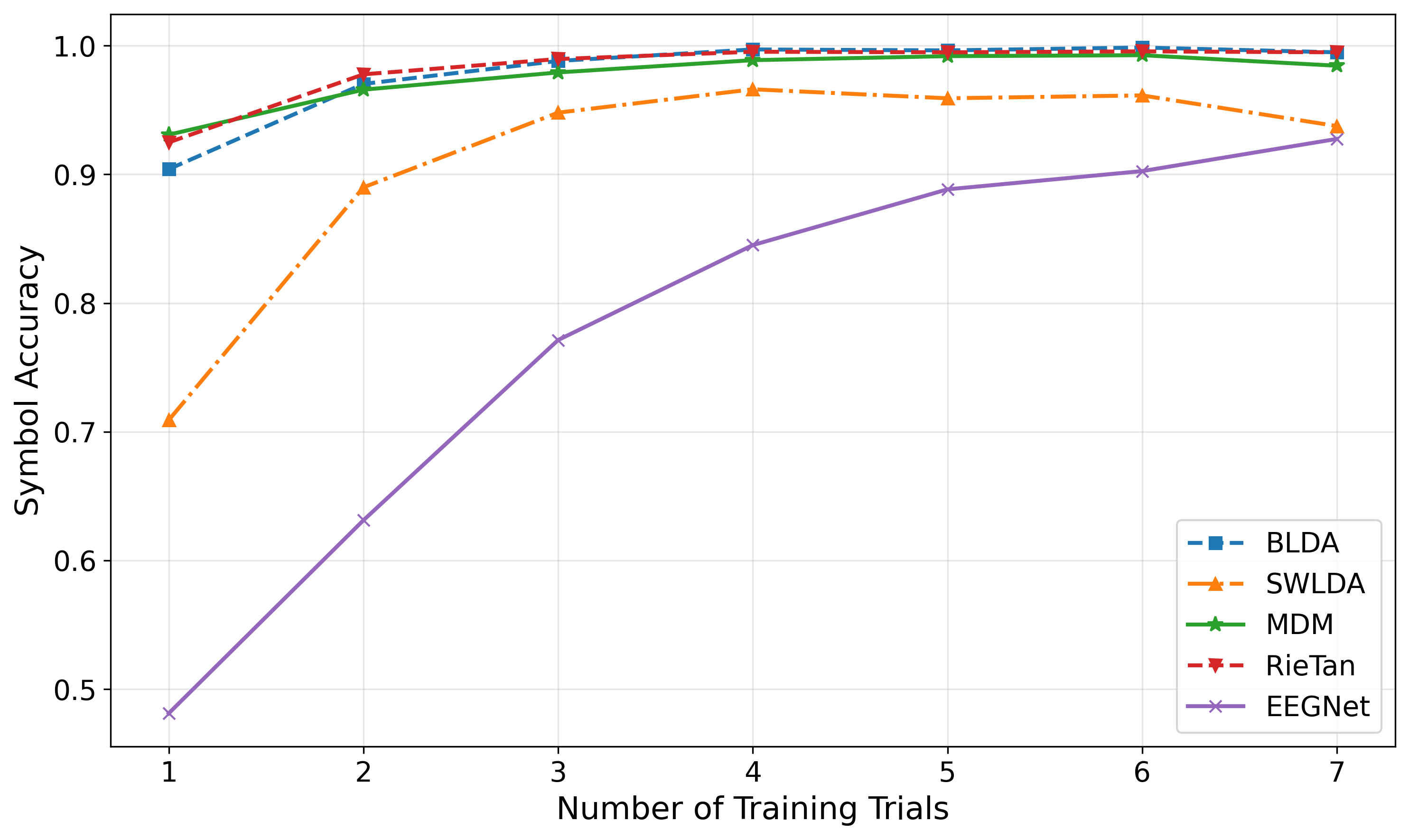}
\caption{Symbol-selection accuracy after 15 stimulus repetitions, where each repetition consisted of highlighting each of the eight symbols once, as a function of the number of training trials. Results were averaged across typically developing participants.}
\label{fig:ecg}
\end {center}
\end{figure}

\subsection{Cross Subject Generalization}
Symbol-selection performance under leave-one-participant-out cross-validation is presented in Table 2. Although all models experience some performance degradation, they maintain sufficient performance for use in a practical BCI system, surpassing the commonly cited 70\% engineering benchmark \cite{23}.

\begin{table}[H]
\centering
\caption{Cross-subject classifier Performance. Performance was averaged across held-out typically developing participants. “Acc 15 Reps” denotes symbol-selection accuracy after evidence was accumulated across 15 repetitions, with each repetition consisting of highlighting each of the eight symbols once. $\pm$ denotes standard deviation across participants.}
\begin{tabular}{lcccccc}
\hline
\textbf{Metric} & \textbf{Accuracy} & \textbf{PR-AUC} & \textbf{ROC-AUC} & \textbf{Acc 15 Reps}\\
\hline
BLDA & $87.6 \pm 1.0\%$ & $0.44 \pm 0.11$ & $0.79 \pm 0.05$ & $96.4 \pm 7.6 \%$\\
SWLDA & $87.6 \pm 10.5 \%$ & $0.43 \pm 0.11$ & $0.79 \pm 0.06$ & $81.8 \pm 14.4\% $ \\
MDM & $61.2 \pm 24.8 \%$ & $0.29 \pm 0.07$  & $0.72 \pm 0.06$ & $88.0 \pm 13.7 \% $\\
RieTan & $88.0 \pm 1.0 \% $ & $0.40 \pm 0.09$  & $0.78 \pm 0.05$ & $96.4 \pm 6.7\%$\\
EEGNet & $87.3 \pm 1.1\%$ & $0.37 \pm 0.08$ & $0.78 \pm 0.05$ &  $91.7 \pm 10.6 \%$\\
\hline
\end{tabular}
\end{table}

\subsection{Classifiers Performance in Children with motor difficulties}

The repetition vs symbol-selection accuracy curves are shown for each of the subjects with motor difficulties in Figure 3. All classifiers exhibit good performance excluding SWLDA in which accuracy drops when more repetitions are accumulated at some points for P1 and P3. This may reflect SWLDA's sensitivity to noise between trials. While this is a smaller dataset for children with motor difficulties, these results provide preliminary evidence for the feasibility of these algorithms for this population, which is frequently the target of P300 symbol-selectors.

\begin{table}[H]
\centering
\caption{Classifier performance in children with motor difficulties. “Acc 15 Reps” denotes symbol-selection accuracy after accumulating evidence across 15 repetitions, with each repetition consisting of highlighting each of the eight symbols once. $\pm$ denotes standard deviation across participants.}
\begin{tabular}{lcccccc}
\hline
\textbf{Metric} & \textbf{Accuracy} & \textbf{PR-AUC} & \textbf{ROC-AUC} & \textbf{Acc 15 Reps}\\
\hline
BLDA & $91.7 \pm 2.1\%$ & $0.65 \pm 0.13$ & $0.88 \pm 0.05$ & $100 \%$\\
SWLDA & $91.0 \pm 2.6 \%$ & $0.59 \pm 0.15$ & $0.87 \pm 0.05$ & $91.7 \pm 14.4 \%$ \\
MDM & $84.0 \pm 6.6\%$ & $0.56 \pm 0.22$ & $0.85 \pm 0.06$ & $100 \%$\\
RieTan & $91.0 \pm 2.0 \%$ & $0.65 \pm 0.12$ & $0.87 \pm 0.04$ & $100 \% $\\
EEGNet & $89.0 \pm 1.0\%$ & $0.51 \pm 0.13$ & $0.83 \pm 0.06$ & $100 \% $\\
\hline
\end{tabular}
\end{table}

\begin{figure}[!ht]
    \centering
    \begin{subfigure}[b]{0.32\textwidth}
        \centering
        \includegraphics[width=\textwidth]{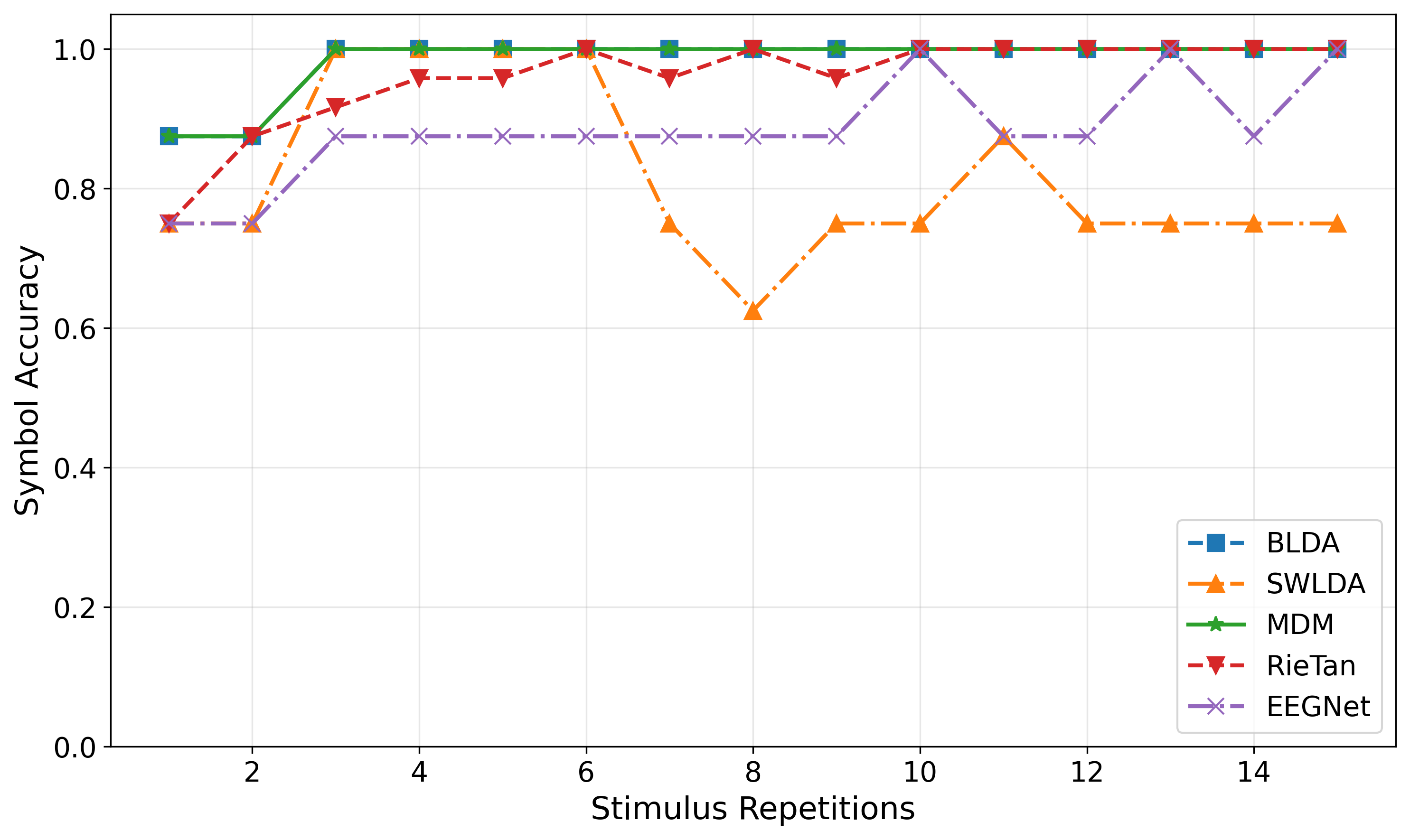}
        \caption{P1}
        \label{fig:sub1}
    \end{subfigure}
    \hfill
    \begin{subfigure}[b]{0.32\textwidth}
        \centering
        \includegraphics[width=\textwidth]{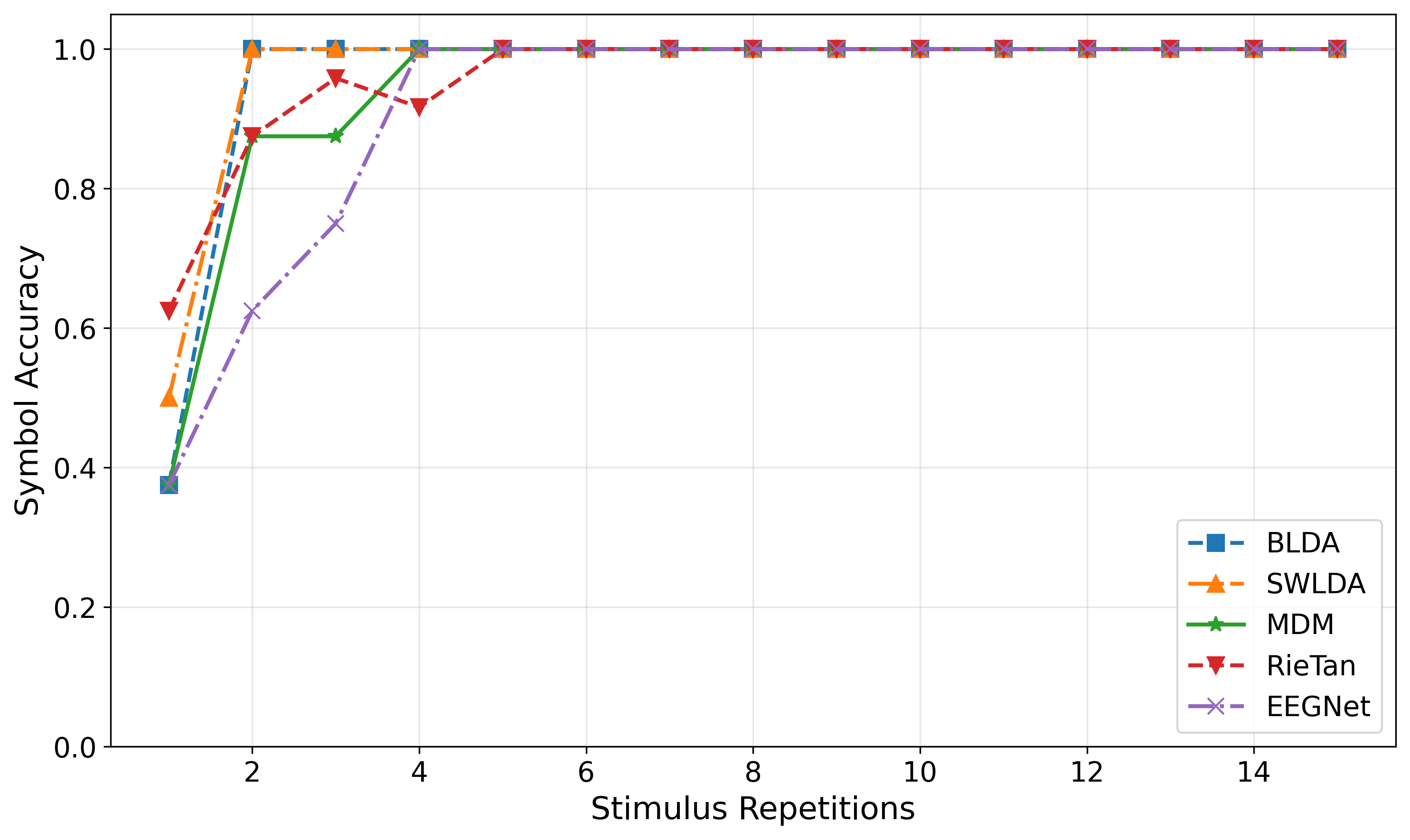}
        \caption{P2}
        \label{fig:sub2}
    \end{subfigure}
    \hfill
    \begin{subfigure}[b]{0.32\textwidth}
        \centering
        \includegraphics[width=\textwidth]{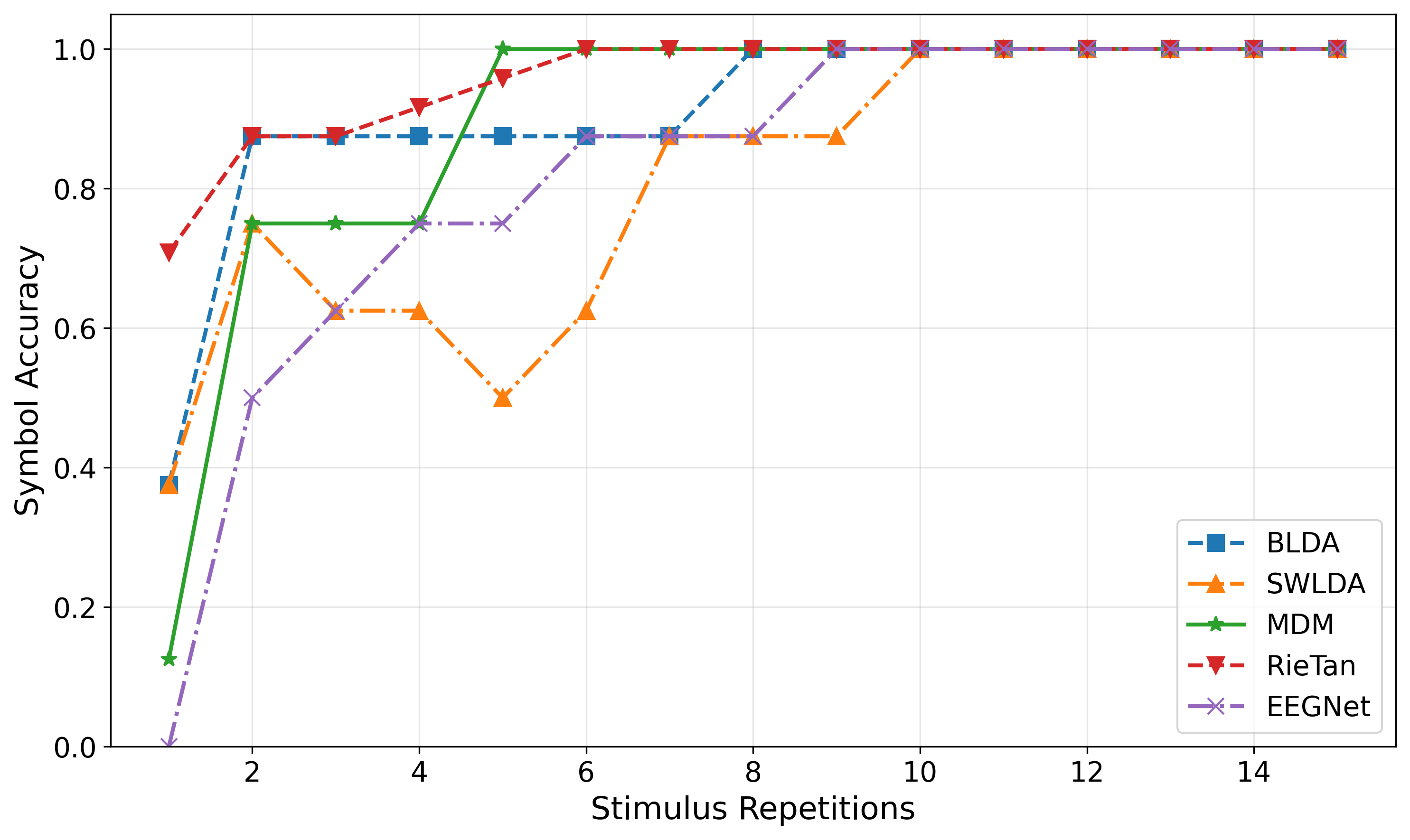}
        \caption{P3}
        \label{fig:sub3}
    \end{subfigure}
    \caption{Symbol-selection accuracy as a function of the number of accumulated stimulus repetitions for the three children with motor difficulties (P1–P3). Each repetition consisted of one presentation of each of the eight symbols.}
    \label{fig:overall}
\end{figure}

\subsection{Electrode Selection}
The two classifiers used in the electrode analysis are BLDA and RieTan. The electrodes vs. accuracy curves from the SBS are shown in Figure 4. Both curves indicate that best performance occurs when around 7-18 electrodes are in the model. Figure 5 shows the Topomaps marked with the electrodes that appear in the last 5, 10, and 15 average position of removal from the model.\\

Using these two topomaps, 8 and 16 electrode reduced montages, shown in Figure 6, were created and tested with BLDA and RieTan and compared with the performance of the full montage. Figure 7 compares symbol-selection accuracy across the full, 16-electrode, and eight-electrode montages for BLDA and RieTan as evidence accumulated over successive stimulus repetitions. Overall, accuracy decreased modestly as the number of electrodes was reduced, with the full montage generally achieving the highest performance, followed by the 16-electrode and eight-electrode montages. For RieTan, the difference was most apparent at lower and intermediate numbers of repetitions, where the reduced montages—particularly the eight-electrode montage—required more accumulated stimulus presentations to approach the performance of the full montage. The differences became smaller as additional repetitions were accumulated. BLDA showed less separation among the three montages, suggesting that its symbol-selection performance was comparatively less affected by electrode reduction. A Friedman test across typically developing participants  did not reveal a significant effect of montage choice in terms of symbol selection accuracy at 15 repetitions for both classifiers ($\chi^2(2) = 2, p = 0.37$ for both); however, it did significantly affect PR-AUC ($\chi^2(2) = 34.33, p < 0.001$ for BLDA and $\chi^2(2) = 38.58, p < 0.001$ for RieTan) suggesting that while reducing electrode sets can lower single epoch performance metrics such as PR-AUC, the symbol accuracy after accumulating evidence may not be significantly affected.

\begin{figure}[!ht]
\begin {center}
\includegraphics[width=0.6\textwidth]{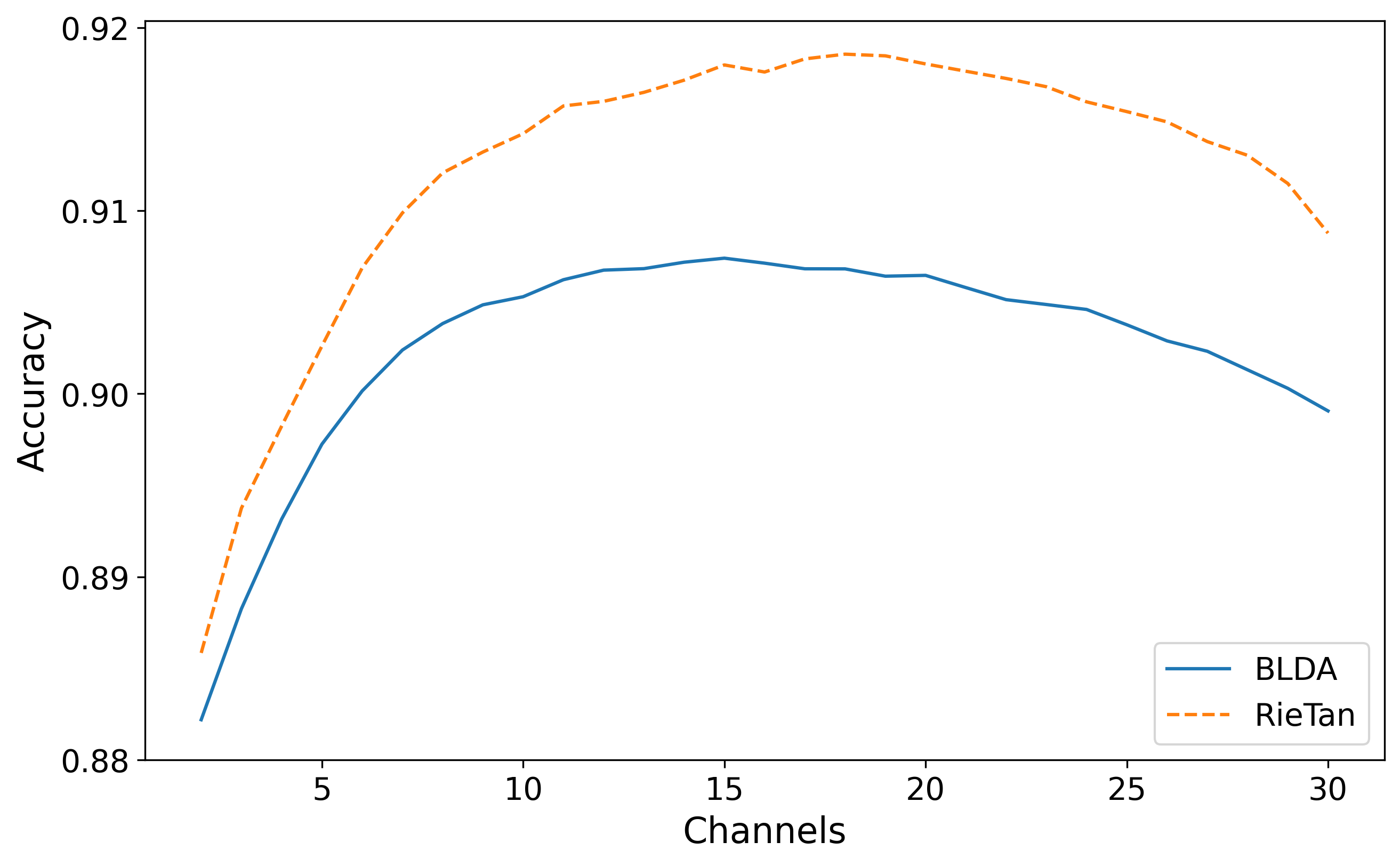}
\caption{ Mean epoch-level classification accuracy as a function of the number of electrodes retained during sequential backward selection for BLDA and RieTan. Results were averaged across typically developing participants.}
\label{fig:ecg}
\end {center}
\end{figure}

\begin{figure}[!ht]
    \centering
    \begin{subfigure}{0.45\textwidth}
        \centering
        \includegraphics[width=\textwidth]{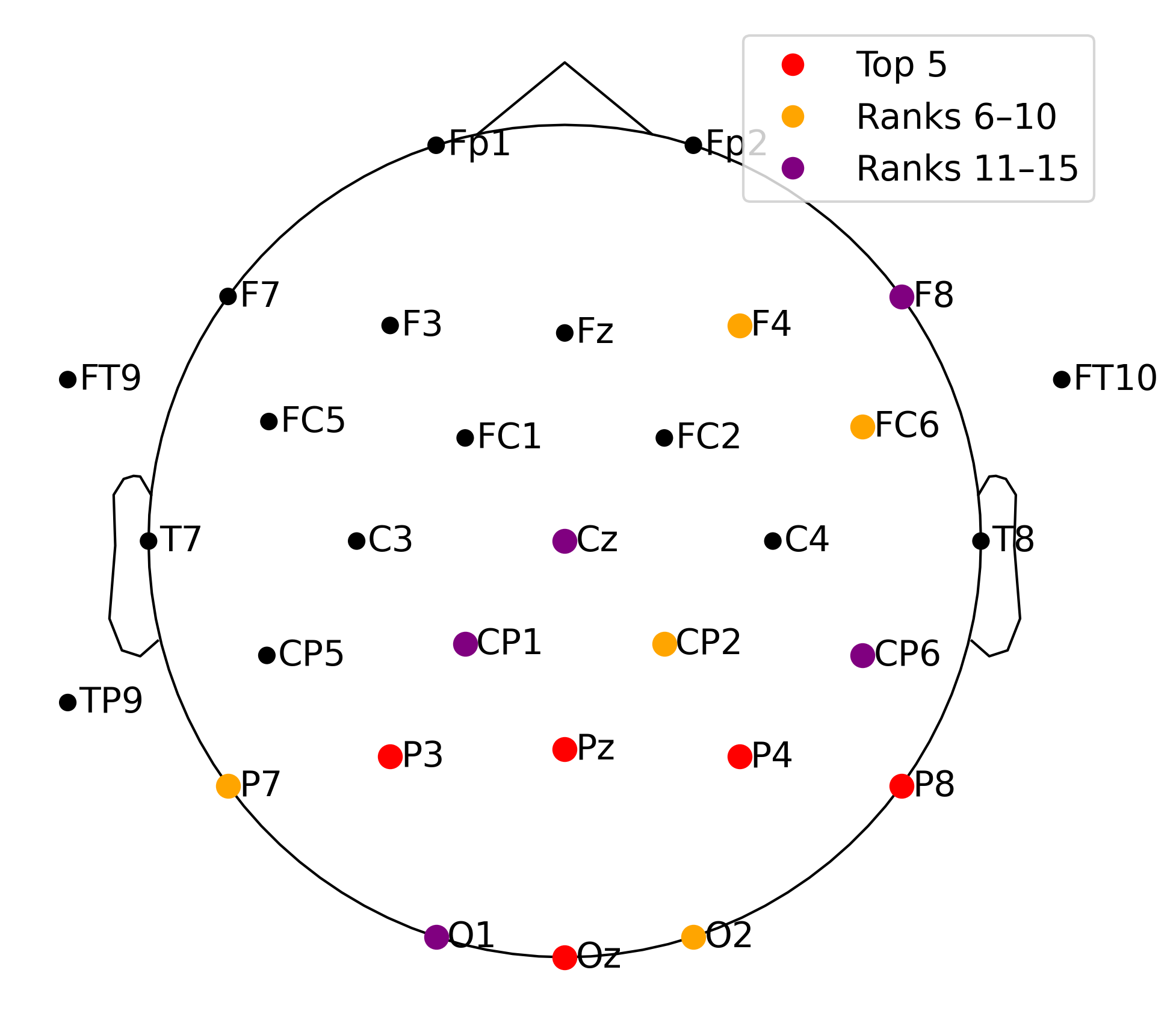}
        \caption{BLDA}
        \label{fig:blda_topo}
    \end{subfigure}
    \hfill
    \begin{subfigure}{0.45\textwidth}
        \centering
        \includegraphics[width=\textwidth]{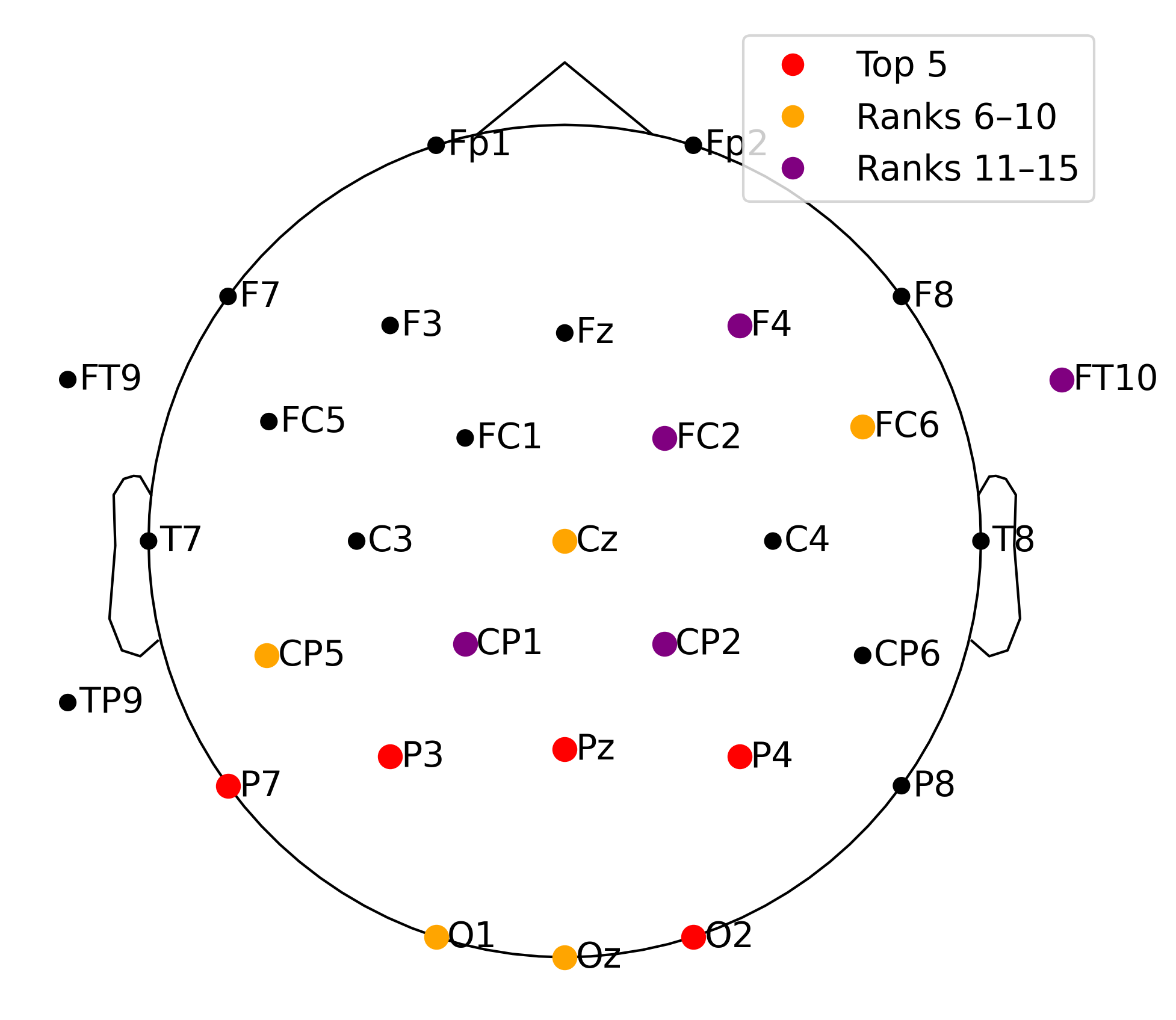}
        \caption{RieTan}
        \label{fig:riemann_topo}
    \end{subfigure}

    \caption{Average electrode-retention rankings obtained through sequential backward selection (SBS) for (a) BLDA and (b) RieTan. Electrodes retained until later stages of the selection procedure received higher rankings, indicating greater importance to classifier performance.}
    \label{fig:topo_comparison}
\end{figure}

\begin{figure}[!ht]
\begin {center}
\includegraphics[width=0.45\textwidth]{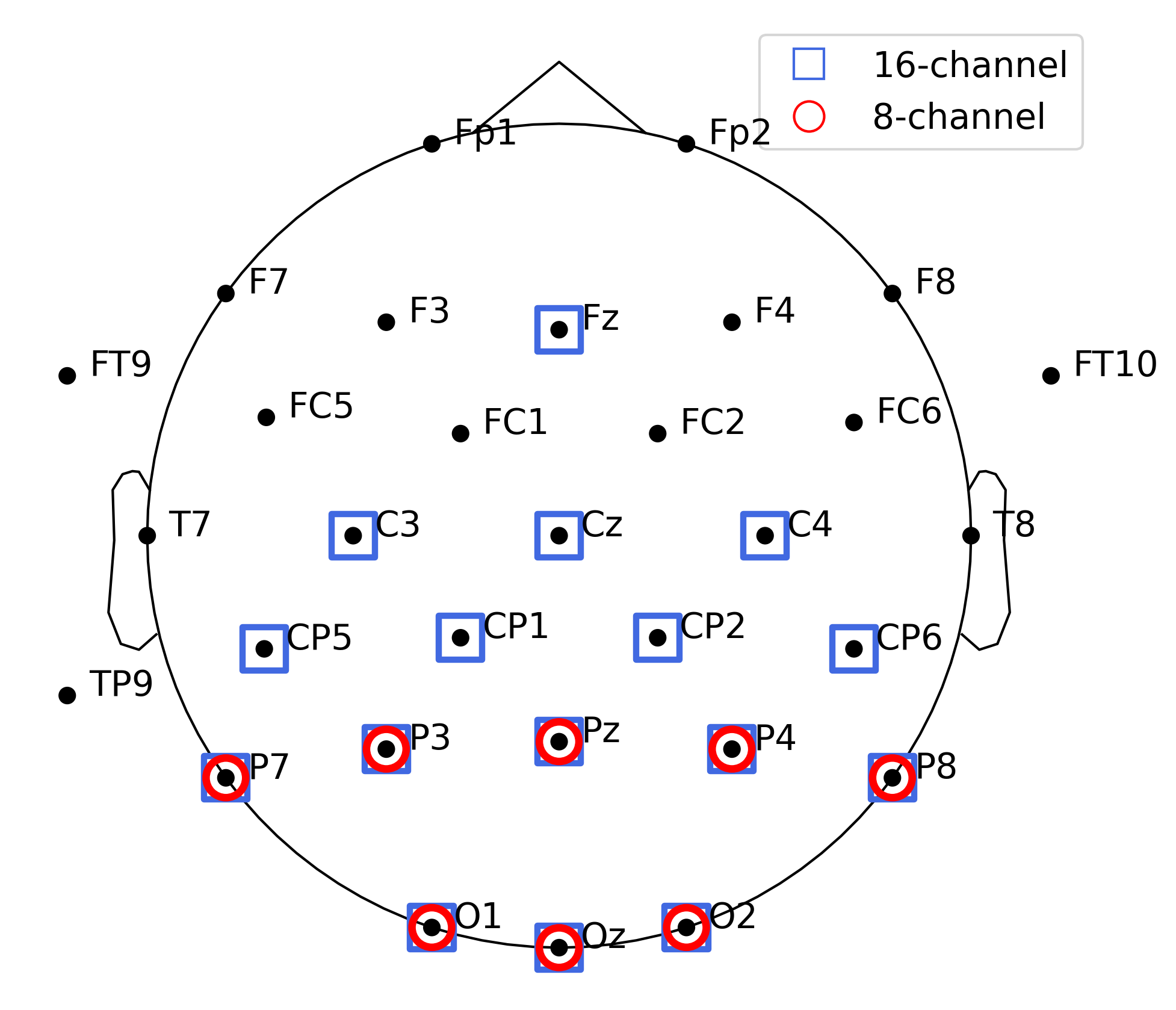}
\caption{Reduced 8- and 16-electrode montages derived from the sequential backward-selection rankings. The 8-electrode montage is nested within the 16-electrode montage.}
\label{fig:ecg}
\end {center}
\end{figure}

\begin{figure}[!ht]
    \centering
    \begin{subfigure}{0.48\textwidth}
        \centering
        \includegraphics[width=\textwidth]{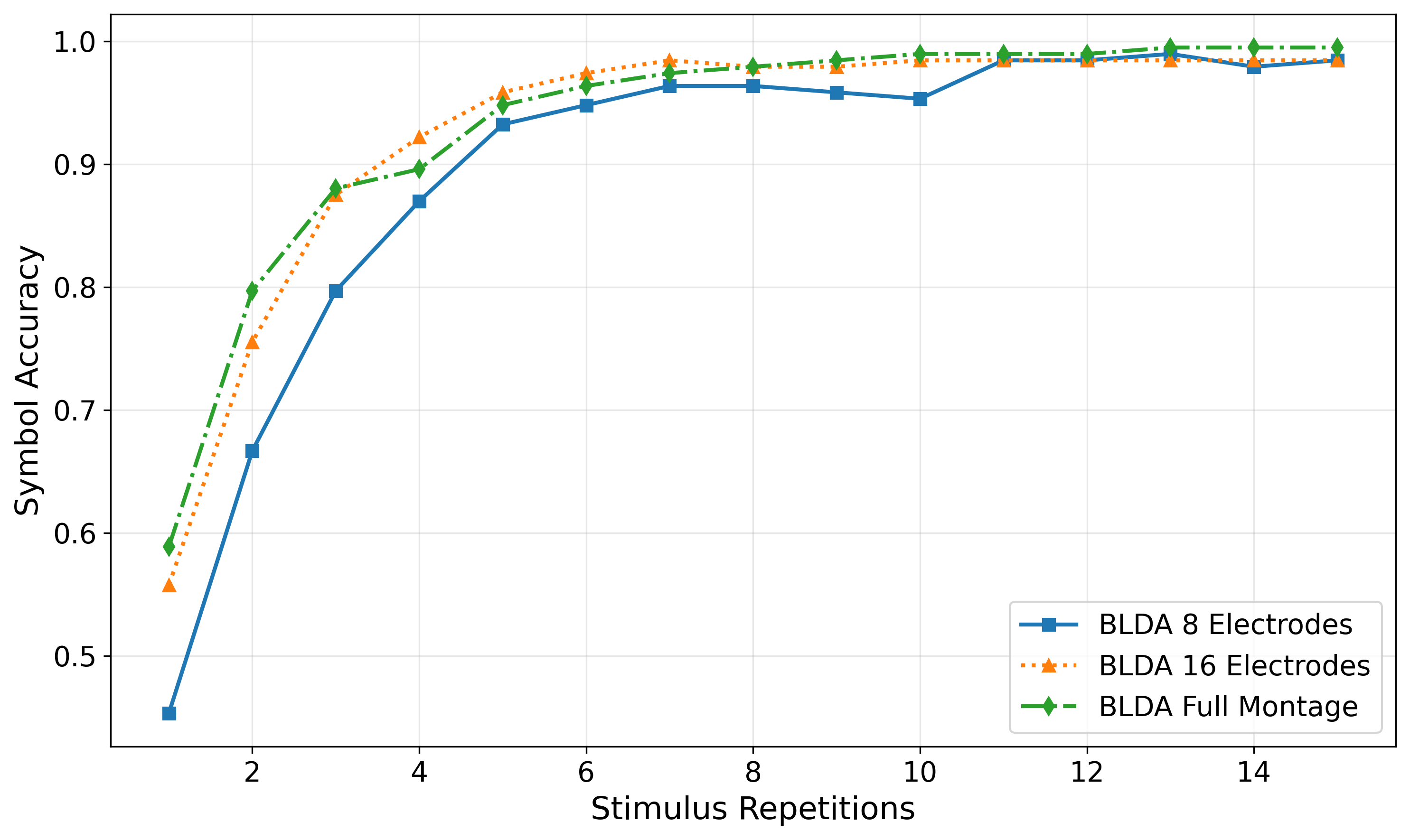}
        \caption{BLDA}
        \label{fig:blda_montage}
    \end{subfigure}
    \hfill
    \begin{subfigure}{0.48\textwidth}
        \centering
        \includegraphics[width=\textwidth]{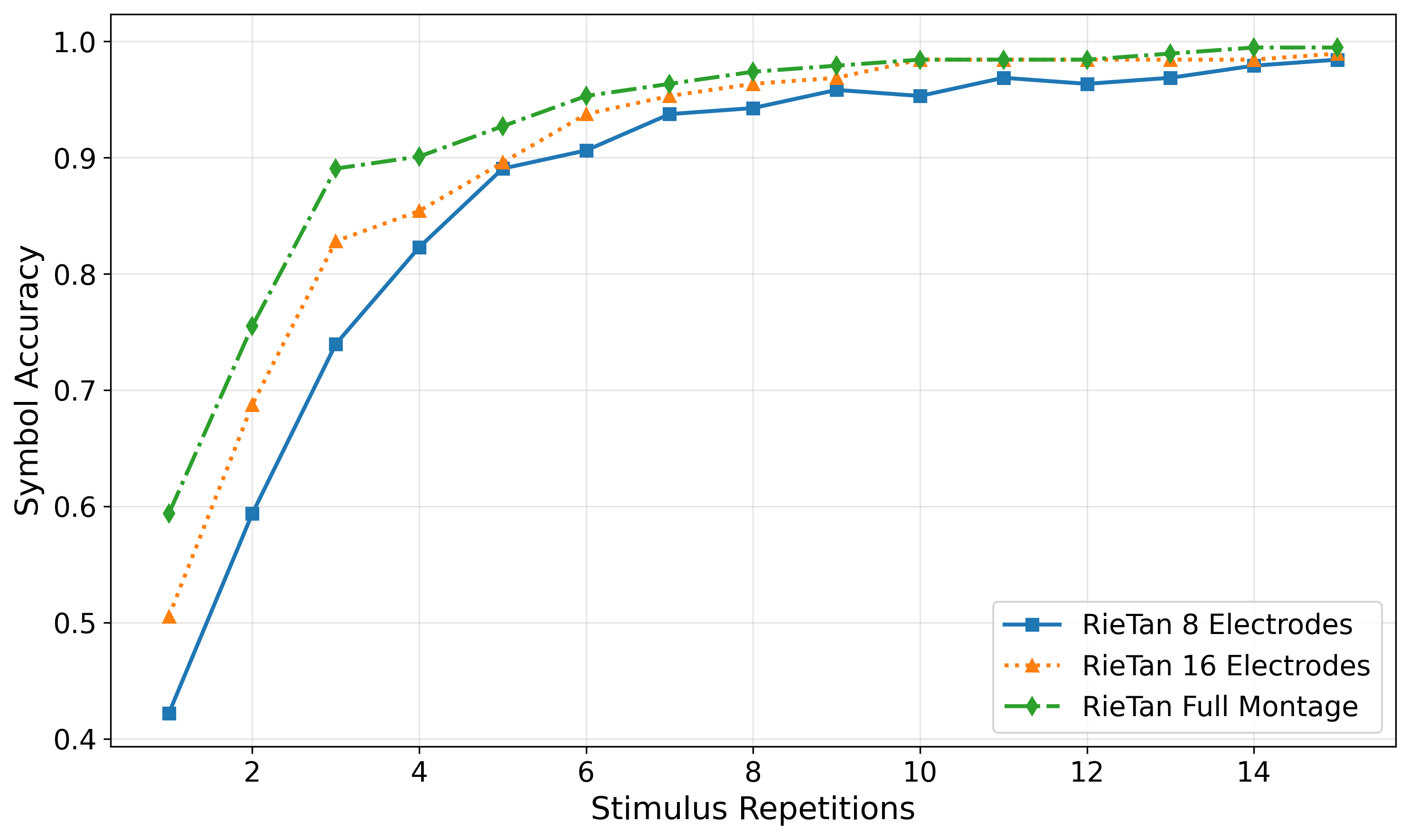}
        \caption{RieTan}
        \label{fig:riemann_montage}
    \end{subfigure}

    \caption{Symbol-selection accuracy as a function of the number of accumulated stimulus repetitions for BLDA and RieTan using the full, 16-electrode, and 8-electrode montages. Each repetition consisted of one presentation of each of the eight symbols, and results were averaged across typically developing participants.}
    \label{fig:montage_comparison}
\end{figure}

\subsection{Electrode Selection in Children with motor difficulties}
The SBS electrode analysis with BLDA was repeated for the three participants with motor difficulties. The electrode rankings, along with the average ranking, are shown in Fig. 8. Electrode rankings were more heterogeneous across these participants than across the typically developing participants, making the selection of a single global reduced montage less straightforward. Given this heterogeneity and the small sample size, reduced-montage classifier analysis was not performed for these participants.

\begin{figure}[!ht]
    \centering
    \begin{subfigure}[b]{0.48\columnwidth}
        \centering
        \includegraphics[width=.8\linewidth]{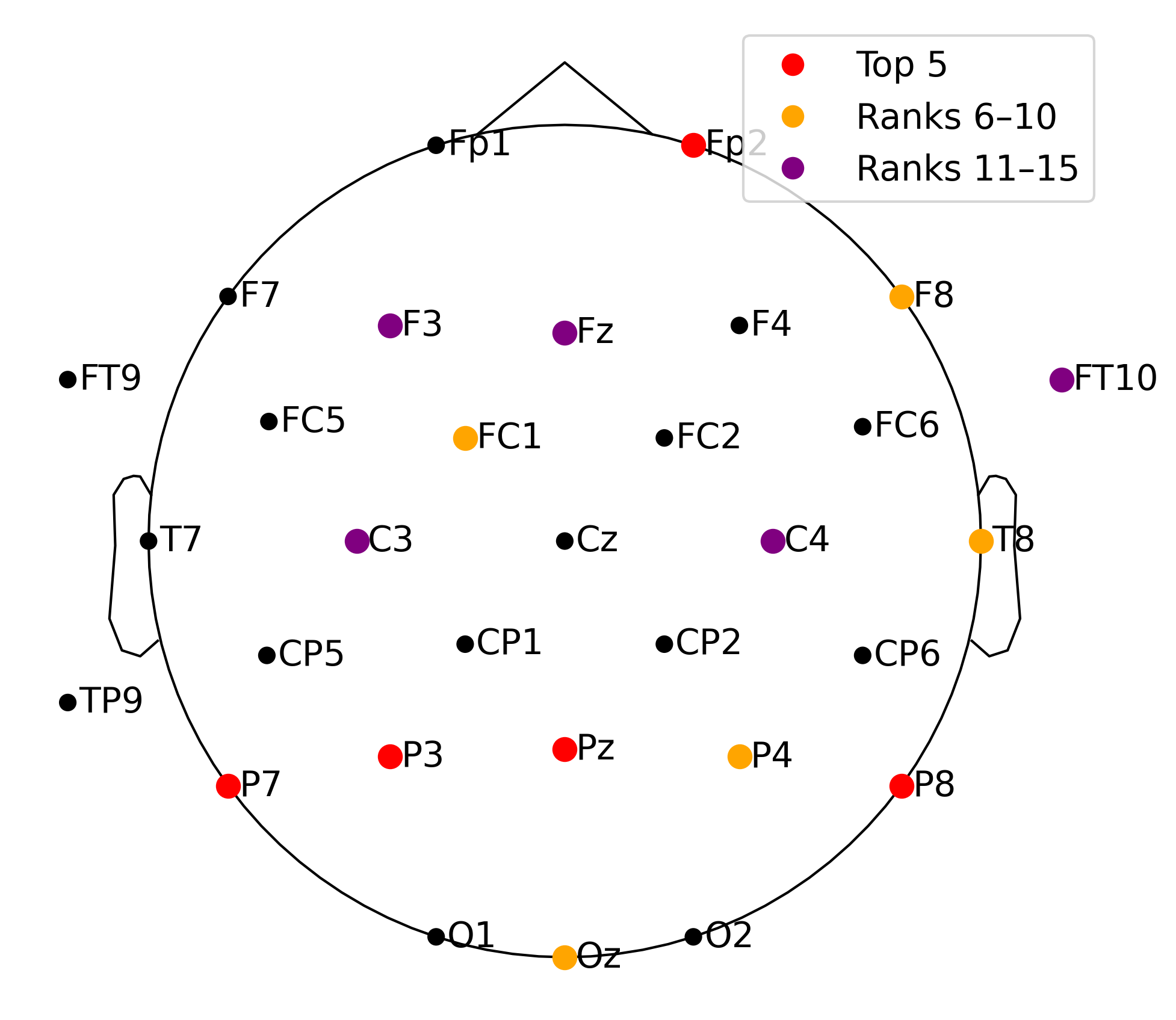}
        \caption{P1}
        \label{fig:sub1}
    \end{subfigure}
    \hfill
    \begin{subfigure}[b]{0.48\columnwidth}
        \centering
        \includegraphics[width=.8\linewidth]{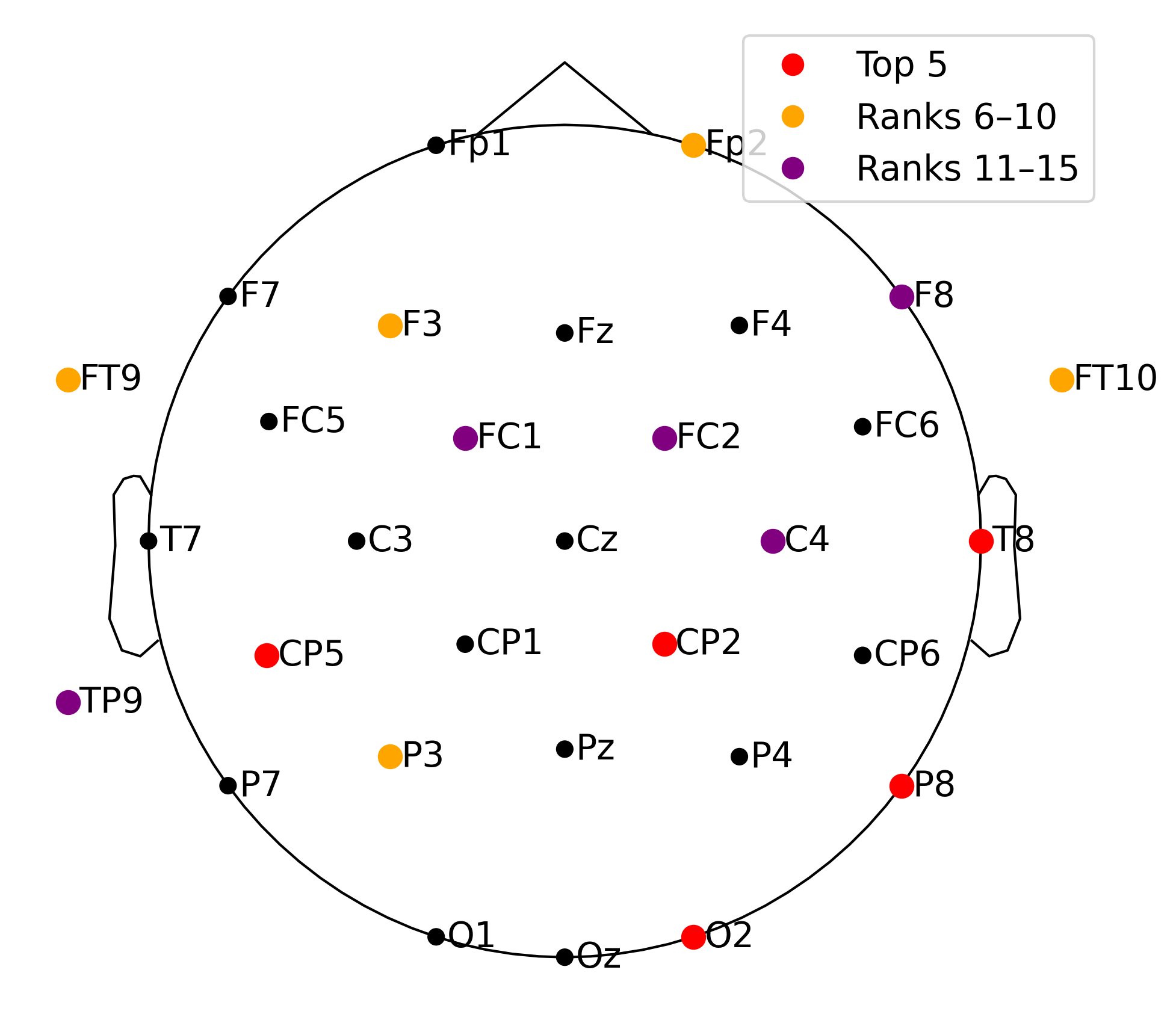}
        \caption{P2}
        \label{fig:sub2}
    \end{subfigure}

    \vspace{0.5em}

    \begin{subfigure}[b]{0.48\columnwidth}
        \centering
        \includegraphics[width=.8\linewidth]{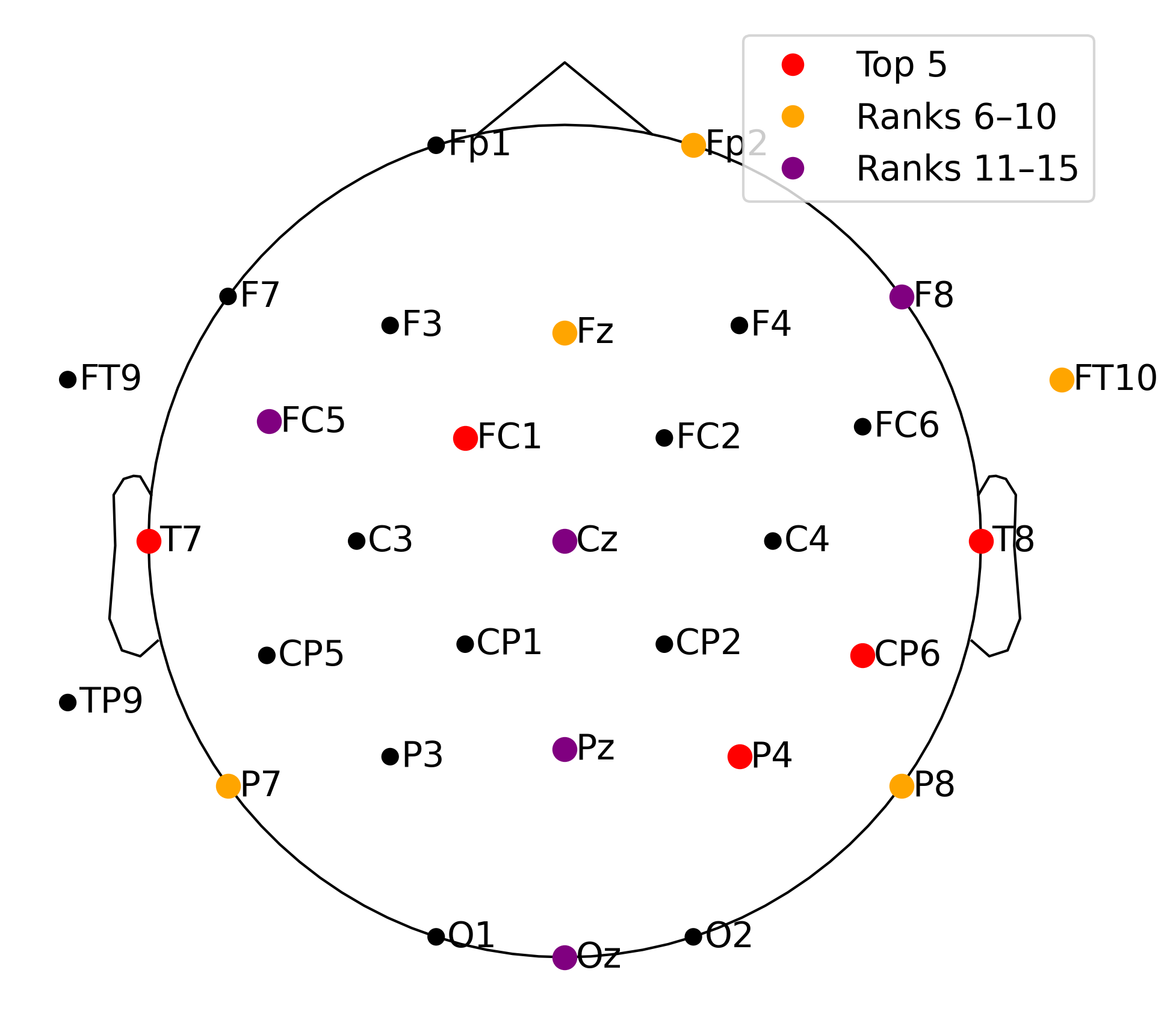}
        \caption{P3}
        \label{fig:sub3}
    \end{subfigure}
    \hfill
    \begin{subfigure}[b]{0.48\columnwidth}
        \centering
        \includegraphics[width=.8\linewidth]{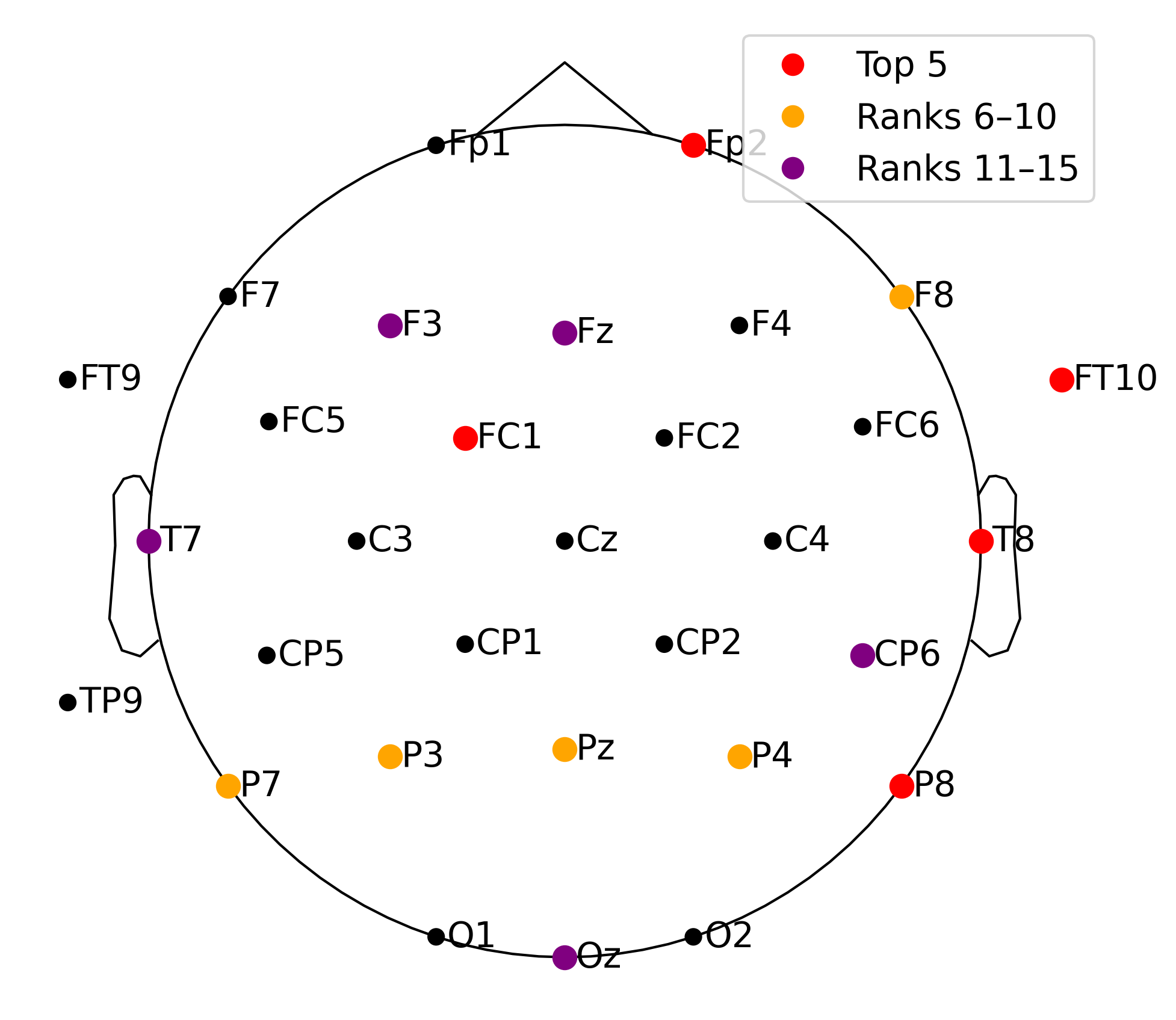}
        \caption{Average}
        \label{fig:sub4}
    \end{subfigure}

    \caption{BLDA electrode-retention rankings obtained through sequential backward selection for the three participants with motor difficulties: (a) P1, (b) P2, and (c) P3, with (d) the average ranking across participants. Electrodes retained until later stages received higher rankings, indicating greater importance to classifier performance. Colors denote electrodes ranked within the top 5, 6–10, and 11–15 positions.}
    \label{fig:four_subfigures}
\end{figure}

\FloatBarrier
\section{Discussion}
This study compared five commonly used classification approaches for a pictorial P300 symbol selector that presented eight symbols in a \(2 \times 4\) grid. The classifiers were evaluated in typically developing children and children with motor difficulties, with additional analyses examining their training-data requirements, cross-participant generalizability, and performance with reduced-electrode montages. Within participants, BLDA and RieTan achieved the highest overall performance, each reaching a mean symbol-selection accuracy of 99.5\% after 15 stimulus repetitions in typically developing children. BLDA also produced the highest PR-AUC and required substantially less training and inference time than the two Riemannian methods evaluated,  MDM and RieTan. These findings suggest that strongly regularized linear classifiers can provide an effective balance between decoding performance and computational efficiency for pediatric P300 BCIs.\\

The Riemannian methods, along with BLDA, were particularly effective when limited participant-specific training data were available. MDM, RieTan, and BLDA achieved greater than 90\% symbol-selection accuracy after 15 repetitions when trained using only one trial, with both Riemannian methods slightly outperforming BLDA.
This finding is clinically relevant because lengthy calibration procedures can increase fatigue and reduce engagement, particularly among pediatric users. However, the two Riemannian approaches differed under cross-participant evaluation. RieTan maintained a mean symbol-selection accuracy of 96.4\%, whereas MDM decreased to 88.0\% and exhibited considerably greater variability. Thus, RieTan may provide greater robustness when participant-specific calibration data are limited, although this possibility should be evaluated prospectively in a larger sample.

EEGNet did not outperform the simpler linear or Riemannian approaches in this dataset and demonstrated greater variability across participants. Its performance may have been limited by the relatively small amount of participant-specific training data and the substantial target–nontarget class imbalance. However, these mechanisms were not directly evaluated, and the results should not be interpreted as evidence that EEGNet is generally unsuitable for pediatric P300 BCIs. The performance was also affected by a notable low-performing participant, P18, with a 25.0\% symbol-accuracy approximately 4.3 standard deviations below the mean. Removing this outlier, EEGNet achieves 97\% symbol-accuracy. P18 also performed below average for the other classifiers, but achieved greater than 75\% symbol-accuracy for each of them. Future studies should examine whether additional training data, data augmentation, transfer learning, or participant-specific hyperparameter optimization improve its performance.\\

Comparing our ROC-AUC results with those reported in \cite{13} and \cite{12} reveals differences in the relative performance of the classifiers. EEGNet achieved a ROC-AUC of $0.80 \pm 0.09$, substantially lower than the performance reported in \cite{13}. Additionally, the Riemannian methods did not demonstrate a clear advantage over the linear classifiers in our dataset in terms of ROC-AUC, with RieTan achieving a ROC-AUC of $0.89 \pm 0.05$ compared with $0.90 \pm 0.05$ for BLDA and $0.89 \pm 0.06$ for SWLDA. This contrasts with \cite{12}, where the Riemannian classifier achieved a ROC-AUC of 0.89 compared with 0.86 for the linear classifier.\\

The three participants with motor difficulties generally achieved high symbol-selection accuracy after 15 repetitions, demonstrating that the evaluated approaches could detect task-relevant P300 responses in these individuals. However, these findings should be considered exploratory because the sample included only one child with cerebral palsy and two children with Duchenne muscular dystrophy. The diagnostic heterogeneity and small sample prevent group-level conclusions or direct comparisons with typically developing participants. The heterogeneous electrode rankings observed among these participants further suggest that individualized electrode selection may be particularly important for users with neurological or neuromuscular conditions.\\

The reduced-montage analysis showed that the eight- and 16-electrode configurations maintained symbol-selection performance broadly comparable to that of the full montage, although performance declined modestly as more electrodes were removed. This small reduction may represent a favorable trade-off for shorter setup times, greater user comfort, and a simpler, more clinically practical BCI system. Electrodes retained most consistently were concentrated over parietal and occipital regions, consistent with the scalp distribution of visually elicited P300 responses. Reducing the number of electrodes could shorten setup time, improve comfort and tolerability, and facilitate implementation outside specialized EEG laboratories. However, because the global reduced montages were derived and evaluated using the same participant sample, their reported performance may be optimistic. Future work should define the reduced montage using an independent development sample or nested cross-validation and then validate it prospectively in new participants.\\

Several additional limitations should be considered. Although three children with motor difficulties were included,
the system was not evaluated specifically in children who
currently use AAC or have complex communication needs.
Moreover, all analyses were performed offline using data collected in a controlled environment. Therefore, these
early-stage findings do not establish the system’s real-time
usability, communication effectiveness, or acceptability among
its intended users. Performance may also vary with age and
individual characteristics, including attention, cognitive and
language abilities, fatigue, visual processing, and familiarity
with pictorial symbols. Because these factors were not
directly assessed, future studies should examine how they
influence P300 detection and symbol-selection performance
across children at different developmental stages. Each participant completed only eight trials, limiting the amount of training and evaluation data available, particularly for EEGNet. Symbol-selection accuracy after 15 repetitions also does not capture the trade-off between accuracy and selection speed. Future online studies should evaluate calibration time, selection time, information-transfer rate, user workload, fatigue, and performance during sustained use. Larger samples of children with motor difficulties are also needed to determine whether global or individualized electrode montages are most appropriate for intended AAC users.\\

\section{Conclusion}
This early-stage study demonstrates that established linear and Riemannian classifiers can support accurate pictorial P300 symbol selection in typically developing children and shows promising preliminary performance in children with motor difficulties. BLDA provided the strongest balance of symbol-selection accuracy, computational efficiency, and cross-participant generalization, while RieTan performed particularly well when limited participant-specific training data were available. An eight-electrode montage maintained performance broadly comparable to the full montage in typically developing children, suggesting that reduced montages could improve comfort and clinical practicality. However, a consistent reduced montage could not be identified for the children with motor difficulties, indicating that individualized electrode selection may be necessary for this population. Prospective online studies involving children who use AAC are essential to determine whether these approaches support reliable, efficient, and acceptable communication in the intended population.

\section*{Data Availability Statement}
The raw EEG data supporting the findings of this study contain sensitive health information regarding pediatric participants and cannot be made publicly available due to ethical and privacy restrictions governed by the Institutional Review Board. The custom Python implementation of SWLDA is publicly available at \url{https://github.com/AustinBubak/StepwiseLinearDiscriminantAnalysis}. Additional analysis scripts and evaluation code are available from the corresponding author upon reasonable request.

\section*{Declaration of Generative AI and AI-Assisted Technologies}
During the preparation of this work, the authors used AI-assisted tools (Gemini, Claude, ChatGPT) to assist with drafting manuscript text, improving language and readability, and developing and debugging data analysis scripts. After utilizing these tools, the authors reviewed, tested, and validated all generated code, figures, and text, and take full responsibility for the integrity and accuracy of the publication.

\section*{Conflicts of Interest}
The authors have no competing financial interests or personal relationships that could have appeared to influence the work reported in this paper to declare.

\section*{Funding}
This work was supported by National Science Foundation CAREER Award \#2337374 and by National Institutes of Health 1R15HD117277-01.

\end{document}